\documentclass[referee]{raa}
\usepackage{graphicx}        % For eps figures, newer & more powerfull
\usepackage{amssymb}        % useful mathematical symbols
\usepackage{xcolor}           % For color text: \color command
\usepackage{natbib}
\usepackage{amssymb,amsmath}
\usepackage[pagebackref=true]{hyperref}
\usepackage{xcolor} % если этого пакета нет в шаблоне
\bibpunct{(}{)}{;}{a}{}{,}
\hypersetup{colorlinks=true,linkcolor=red, citecolor=blue, urlcolor=red}
\graphicspath{{./}{}}
\begin{document}
\volnopage{ {\bf 20XX} Vol.\ {\bf X} No. {\bf XX}, 000--000}

   \setcounter{page}{1}
   \author{Robert Sych,
   \inst{1,*} 
    \footnotetext{$*$Corresponding Authors, these authors contributed equally to this work.}, Zhe Xu\inst{2,3} }
			
   \institute{Institute of Solar-Terrestrial Physics SB RAS,  Irkutsk 664033, Russia; {\it sych@iszf.irk.ru}\\
        \and
            Yunnan Astronomical Observatory, National Astronomical Observatories, Chinese Academy of Sciences, Kunming 650216, China\\
	      \and
            Yunnan Key Laboratory of Solar Physics and Space Science, Kunming 650216, China \\
\vs \no
   {\small Received 2026 September 15; accepted } }

	\title{Seismic Response of the Solar Atmosphere \\ to Magnetic Flux Emergence}

\abstract{We present a multiwavelength study of the seismic  response of the solar atmosphere to the magnetic flux emergence and the formation of active region NOAA 13641. The data collected by the Solar Dynamics Observatory during the period from April 12 to April 15, 2024, were analyzed. Data analysis was performed using pixel-by-pixel wavelet filtering of images at different wavelengths. A relationship of oscillation power was established depend from the period and the photospheric magnetic field strength by constructing \textsl{B-P} diagrams. Low-frequency components were found to appear one day before the first visible signs of the active region. High-frequency components appear later, indicating a sequential transition of wave disturbances from lower to higher frequencies. Acoustic halos associated with magnetic fields at the boundaries of the facular region and penumbrae were detected. Their first appearance coincided with an increase in the magnetic field variation above background values. The observed decrease in the oscillation period during the transition from the facular region to the sunspot umbra can be explained by the dependence of the cutoff frequency of slow magnetoacoustic waves on the field inclination. The study reveals a connection between the evolution of the magnetic field, the spatial structure of the sources, and their helioseismic signatures.
}

\authorrunning{Robert Sych et al.}            %author_head in even pages
   \titlerunning{Seismic Response to Magnetic Flux Emergence}  % title_head in odd pages
   \maketitle

\section{Introduction}
\label{sect:intro}

The release of magnetic flux from the subphotospheric level of the Sun into the atmosphere is a major driver of activity at all heights \citep{2014LRSP...11....3C, ToriumiYokoyama2012}. The emergence of magnetic flux tubes through the convection zone not only changes the magnetic field topology but also triggers intense wave activity in the surrounding regions \citep{Parker1979, Fan2009, Charbonneau2010}. Acoustic and magnetoacoustic waves propagate upward and can be observed at various heights, from the photosphere to the corona. Understanding the seismic response at different levels of the solar atmosphere provides valuable insights into the evolution of subsurface fields, the sources of chromospheric and coronal heating, and the relationships between different layers of the solar atmosphere \citep{2015LRSP...12....6K, Morton2012}.

There is a connection between the subsurface dynamics of plasma and turbulent motions that cause stochastic excitation of acoustic and surface gravity waves in the atmosphere. Changes in these oscillations can provide information about the subsurface properties of flows that are affected by the emerging magnetic flux. Helioseismological methods offer a unique opportunity to diagnose the dynamics that precede the emergence of a flow.

The first signs of the emergence of active regions can be detected using the analysis of images in the $\mathrm{H}\alpha$ line \citep{Kurokawa2000, Yoshimura2003}  and by studying the evolution of surface flows. Also, strong deviations in time from the average value during the passage of waves through the solar atmosphere can be associated with variations in acoustic power at greater depths \citep{Kosovichev1999, Ilonidis2011, Toriumi2012, Schunker2024, Kosovichev2025}.

Using the helioseismic method, \cite{2013ApJ...762..131B} showed statistically significant changes in subsurface flows and wave speeds observed before the formation of an active region. \cite{Barnes2014} demonstrated that precursors of an active region can be detected within a day by measuring variations in the surface magnetic field. \cite{Stefan2023} identified deviations in the average phase time of wave propagation in 46 large regions, revealing a connection between subsurface signals and the surface magnetic field.

 A manifestation of wave–magnetic field interaction is the seismic (acoustic) halo as a ring of enhanced oscillation power surrounding strong magnetic structures (sunspots and plages) at high frequencies. Seismic halos are observed above regions with weak to moderate photospheric magnetic fields and have been studied since the early 1990s \citep{Braun1992, HindmanBrown1998}. Recent works by \cite{Rajaguru2013, 2008ApJ...680.1457H}, using height-dependent data, showed that these halos arise from the conversion of acoustic waves into magnetoacoustic waves in the magnetic canopy, followed by partial reflection and interference. Nevertheless, the detailed spatial and temporal evolution of the seismic response during flux emergence, in particular how oscillation periods and phase characteristics change in the different structural components (penumbra, umbra, facular regions, and quiet Sun) as the active region develops, remains poorly explored.

Despite the significant progress in identifying the precursors of active regions, there are still open questions about the relationship between the subsurface dynamics of the magnetic field and the occurrence of oscillations and waves at different heights. There are also open questions about the physical mechanisms responsible for these processes. In particular, further research is needed to understand the sequence of activation of spectral components, the spatial localization of narrowband sources, and how this process relates to the evolution of the new magnetic field.

In our work, we present a comprehensive multiwavelength study of the seismic response of the solar atmosphere to the magnetic flux emergence and the formation of active region NOAA 13641. We used continuous 82-hour observations of the line-of-sight (LOS) magnetic field strength obtained by the Helioseismic and Magnetic Imager (HMI, \cite{Schou2012, Scherrer2012}) onboard the Solar Dynamics Observatory (SDO, \cite{2012SoPh..275....3P}) with a high temporal resolution of 45 seconds. This allowed us to cover the global changes of the field in the emerging active region and track the temporal behavior of oscillation harmonics with high spectral resolution. 

We prepared a detailed spatial analysis of one-hour data using sets of images of the active region obtained by SDO in six spectral channels  (LOS magnetic field strength, Doppler velocity, continuum intensity, and ultraviolet (UV) and extreme-ultraviolet (EUV) wavelengths of 1700~{\AA}, 304~{\AA}, and 171~{\AA}). This allowed us to cover all heights from the photospheric level to the corona and to analyze temporal changes in the spectral structure of oscillations in various spatial elements of the active region (AR) -   
 faculae, pores, penumbrae, umbrae, dark nuclei as well as the quiet Sun. We established relationships between spatial reconfiguration of the region at different heights, changes in the magnetic field strength at the photospheric level, and seismological parameters of oscillations.

We have developed a novel digital technique of spectral data processing as modified \textsl{B–$\omega$} diagrams \citep{Stangalini2021} based on pixel-by-pixel wavelet filtering of images (PWF analysis), \cite{2008SoPh..248..395S}. These diagrams show how the narrowband power of oscillations at a certain periodicity \textsl{(P)} changes with the strength of the magnetic field \textsl{(B)} at the photospheric level for all pixels of the images. We have applied these \textsl{B-P} diagrams to identify predictive features of emerging activity.

The results obtained made it possible to understand how the spectra of oscillations in different sources of the active region change during the evolution of a new magnetic flux, from its origin to emergence on the surface. In addition, this study helped to determine the physical processes occurring at the same time and to develop criteria for predicting the occurrence of active regions.

The paper is organized as follows: Section 1 presents the topic of the paper; Section 2 describes the observation and data analysis; Section 3 presents the obtained results; Section 4 considers the physical processes associated with the appearance of oscillations and their relationship with the emergence of a new magnetic field; and Section 5 draws conclusions from the obtained results.

\section{Observations and Data Analysis}

We studied the seismic response of the solar atmosphere to the emergence of magnetic flux and the formation of the active region NOAA 13641. Observations were performed in the ultraviolet and optical ranges over four days, from 06:00 UT on April 12, 2024 until 16:00 UT on April 15, 2024.

In the first stage of the study, 82 hours of high-temporal-resolution observations of changes in the group's magnetic field were carried out during its emergence. The goal of this stage was to establish global relationships between the spatial restructuring of the field and its seismological parameters. 

In the second stage, a detailed multiwavelength analysis of six selected hourly intervals was performed. This made it possible to trace and describe in detail the various stages of the group's development: from the first signs of activity to pore and sunspot formation and the onset of decay. Observational data obtained by the Atmospheric Imaging Assembly (AIA, \cite{2012SoPh..275...17L}) onboard the Solar Dynamics Observatory at wavelengths of 1700~{\AA}, 304~{\AA}, and 171~{\AA} were used. We also utilized HMI data, including vector magnetograms, LOS magnetograms, Doppler velocity maps, and continuum images.

The active region studied was located far from the limb, and its spatial structure did not vary significantly due to projection effects on the solar disk. The choice of temperature channels was designed to study oscillations over a wide range of wavelengths, from the photospheric layer as measured by variations in the LOS magnetic field to the transition region and the corona levels.

It should be noted that data obtained using the SDO telescope cannot be considered measurements at strictly defined heights. The AIA channels have a broad temperature response and cannot be assigned to specific geometrical heights, especially in an evolving active region. However in \cite{2012ApJ...746..119R, 2014A&A...569A..72S, 2025ApJ...989..129S, SychYan2025} clearly demonstrate a relation  of changes time delay, power, nonlinearity of waves, and structuring of waveguides with wavelength, indicating their height dependence. Based on these statements, we refer to “height” as a specific method of atmospheric diagnosis at a given wavelength rather than fixed heights. Any reference to height is a qualitative assessment.

Throughout this paper, oscillation powers are compared only within the same observable, where units and instrumental responses are identical. Comparisons between different observables (magnetic field, continuum intensity, Doppler velocity, and AIA intensities) are qualitative and refer to relative temporal behavior and spectral composition, not to absolute power or wave energy.

The pixel size of the images was 0.6 arcsec, and the temporal resolution was 12 seconds for 304~{\AA} and 171~{\AA}, 24 seconds for 1700~{\AA}, and 45 seconds for the LOS magnetogram, Doppler, and optical image series.  The observation duration and temporal resolution allowed us to study oscillations from Nyquist-limited periods of 24 seconds (304~{\AA}, 171~{\AA}), 48 seconds (1700~{\AA}), and 90 seconds (magnetic field, continuum, and Doppler velocity) to hourly values. The study area was 120 x 120 arc seconds, completely covering the active region.

Calibrated SDO/AIA/HMI images (level 1) were used to obtain the images with differential rotation removed during the observation period. SolarSoft library software was used \citep{FreelandHandy1998} and is available at \href{https://sohowww.nascom.nasa.gov/solarsoft/}{https://sohowww.nascom.nasa.gov/solarsoft/}. Temporal variations of signals were studied for each pixel using a spectral method in the form of pixel-by-pixel wavelet filtering of images \citep{2008SoPh..248..395S}. This method allowed us to obtain the temporal and frequency distribution of oscillation power and to investigate the structure of oscillation sources both spatially and at different heights above the active region.

Previously, \cite{Stangalini2021} employed so-called B–$\omega$ diagrams to investigate how oscillations in pores depend on the magnetic field strength. In these diagrams, each column represents the averaged Fourier power spectrum for each pixel of the image cube, located within a certain range of magnetic field strength. This method was used to analyze one-dimensional spectropolarimetric data at the instrument slit, which does not make it possible to infer the spatial distribution in all angular directions.

A similar visualization method has previously been used in the form of K-$\omega$ diagrams, where K is the spatial wavenumber
\citep{Duvall1988,Krijger2001}. A different diagram construction of the dependence of oscillation power on the sunspot center, taking into account all spatial directions, was proposed by \cite{2014A&A...561A..19Y, Sobotka2013}. This made it possible to use these methods to study irregularly shaped sources, whose centers are not always easily determined.

In our study, we propose a method of constructing \textsl{B-P} diagrams based on PWF analysis \citep{2008SoPh..248..395S}. We used the relationship between the periods of oscillation and the strength of the LOS magnetic field from the vector magnetogram, rather than the frequency. The use of wavelet transforms is due to the non-stationarity of the time series under study. Unlike Fourier spectra, which provide only frequency resolution and no time localization, wavelet analysis provides adaptive time–frequency resolution.

The  \textsl{B–P} diagrams are constructed by preparing narrowband images in the period range of interest, followed by pixel-by-pixel referencing to the strength of the magnetic field. The oscillation parameters for each pixel was detrended with normalization to the average level of the time series.  The diagrams cover the entire space of the studied active region, not just a one-dimensional slice of the sunspot umbra.

The developed method is based on sorting the magnetic field strength of a vector magnetogram from minimum to maximum and obtaining the pixel coordinates that correspond to these values. Knowing the exact field values and their coordinates, we used narrowband images to construct a series of global wavelet spectra. The resulting 40,000 oscillation spectra of the active region form a cloud of points representing oscillation power in field strength – period oscillation coordinates. For smoothing, we applied the Lee filter algorithm \citep{Lee1986}. This digital technique removes speckle noise by generating statistical data in a local neighborhood and comparing them with expected values.

Field boundary values were set from 50 G for the quiet Sun to a maximum of 2300 G in developed sunspot umbrae. The range of oscillation periods was selected from 24 seconds (AIA/304, 171~{\AA}), 48 seconds (AIA/1700~{\AA}), and 90 seconds (HMI/continuum, Doppler velocity, magnetic field) up to 30 minutes.  The period step for obtaining the cube of narrowband images was 0.1 minutes.

To obtain precise values of oscillation periods in the diagrams, we calculated the extrema of the \textsl{B-P} diagrams in the form of skeletons. This allowed us to isolate period values and trace their dynamics with changes in the magnetic field. The diagrams show selected regions where oscillations of a specific period and magnetic field strength prevail. The sources associated with field parameters can be identified. These include the quiet Sun (QS), facular regions, pores, sunspot umbrae and penumbrae.  Total areas of sources inside the magnetic field regions they occupy allowed us to calculate the normalized local spectral profiles for each selected region. 

We also study umbral dark nuclei (DNs) as small-scale dark features observed within the umbra with the maximum value of the magnetic field  \citep{1993ApJ...415..832S, 2008sust.book.....T}. These long-lived details are also associated with pores at the early stage of AR growth, which can show the same set of fine-scale structures as the umbra of mature sunspots.  They remain throughout the life of a sunspot, but their appearance depends on how strong and vertical the magnetic field in the area is. This contrasts with the classical bright umbral dots
, which are formed by magnetoconvection and/or wave interaction in the umbra \citep{Choudhuri1986, Yadav2018, 2018RAA....18..105Z}.  

	\section{Results}  	

\subsection{Spatial Response to Magnetic Flux Emergence}
	
\begin{figure*}%[htpb]
		\centering
\includegraphics[width=15cm]{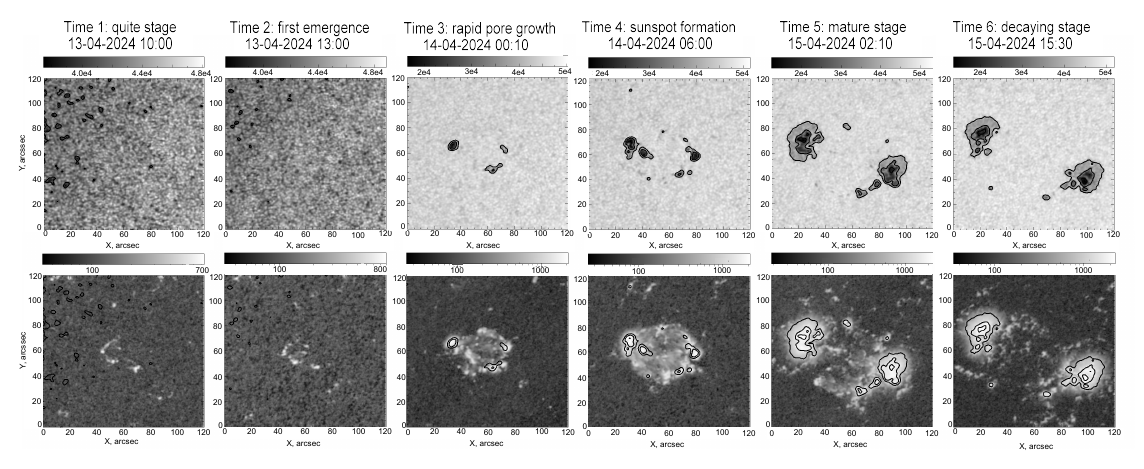}
\caption{Evolution of the magnetic flux and photospheric structure of active region NOAA 13641 from SDO/HMI data for six selected time intervals. The top panels present continuum images that illustrate the formation of pores and sunspots at the photospheric level. 
The bottom panels show the corresponding vector magnetograms on a logarithmic scale. The color bars represent the brightness in the continuum and the strength of the magnetic field in gauss. Contours outline the boundaries of photospheric structures: dark nuclei, umbrae, and penumbrae.}
\label{fig:1}
\end{figure*}

Figure \ref{fig:1} shows the formation of sunspots in the active region NOAA 13641 at the photospheric level (upper panels, continuum) during the emergence of magnetic flux from the subphotospheric level (lower panels, vector magnetogram). The analysis was performed using six selected hourly intervals of SDO/AIA/HMI observations over four days from April 12 to 15, 2024.

\begin{figure*}%[htpb]
		\centering
\includegraphics[width=15cm]{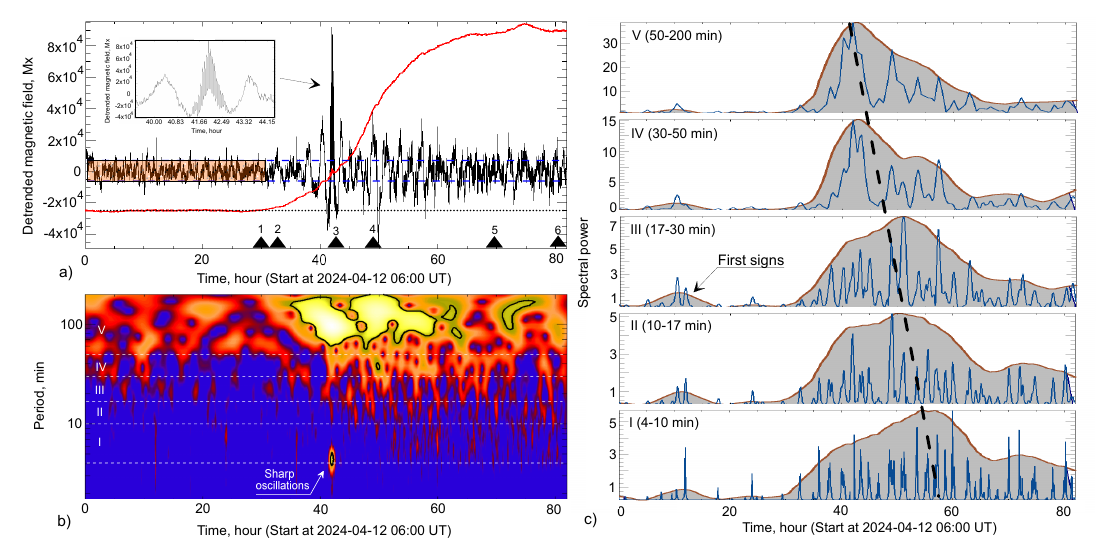}
\caption{(a) Temporal evolution of the absolute LOS magnetic flux of active region NOAA 13641 (red curve) over an 82 hour interval with 45 s cadence. The black curve shows the high-frequency component of field after detrending. The triangles mark the midpoints of the six one-hour intervals T1–T6 selected for detailed analysis. Horizontal blue dashed lines indicate the 1$\sigma$ confidence limits. The black dotted line is the background field value. (b) Wavelet power spectrum of the detrended flux. Horizontal broken lines show the boundaries of the five study bands, labeled with Roman numerals (I–V). The arrow highlights a transient enhancement in 5-minute oscillations coinciding with pore formation. A closer look at this event is presented in panel (a). The blue color indicates the signal background on a logarithmic scale at the 1$\sigma$ level, while the black contour marks the significance threshold at 95\%. (c) Temporal profiles of narrowband harmonics (blue curves) with low-frequency envelopes (shaded contours) for each spectral band. First signs of growing oscillations are shown by an arrow. The inclined line indicates a time lag between the peak origins for different bands.}
\label{fig:2}
\end{figure*}

The emergence of magnetic flux tubes in the solar atmosphere manifests itself in stages, passing through several observable intervals. We selected six of them, each of which can be characterized by the following parameters: a quiet stage (T1, 13.04, beginning at 10:00 UT), a first emergence (T2, 13.04, 13:00 UT), rapid pore growth (T3, 14.04, 00:10 UT), sunspot formation (T4, 14.04, 06:00 UT), a mature stage (T5, 15.04, 02:10 UT), and a decaying stage (T6, 15.04, 15:30 UT).

The maximum magnetic field strength in the region gradually increases from 727 G in the quiet stage to 2288 G for developed sunspots. As the group evolves in continuum, we can see the emergence of separate details in the form of pores, penumbrae, and umbrae of the sunspots, shown by contours. All these changes correlate well spatially with the increase in the emerging magnetic field on the vector magnetograms.

During the initial phase of formation, the opposing magnetic polarities gradually diverge as their velocity slows. Between them, a magnetic field region associated with the facular region at the chromospheric level emerges, reaching its maximum development during sunspot formation (T4 interval). As the field size and strength increase, the emerging magnetic flux tubes begin to effectively suppress convective heat transfer, leading to local plasma cooling and the formation of a series of spatial elements in the form of pores at the photosphere, which we observed on April 14 (T3 and T4 intervals). Subsequently, their growth and merging led to the formation of bipolar sunspots with structuring and the formation of an umbra and penumbra. Black dots also appear in the umbra, which we can distinguish as a separate spatial element in the form of dark nuclei. As the active group disintegrates, the magnetic strength and sunspot area begin to decrease. Fragmentation of the field region associated with the facular region occurs, with changes in brightness on magnetograms.

\subsection{Spectral Dynamics of Magnetic Field Oscillations}

Figure \ref{fig:2}a shows a temporal evolution of line-of-sight magnetic flux   (red curve), plotted without taking into account the field polarity sign (absolute values). We applied wavelet filtering to the low-frequency component of the data to remove the trend and extract the high-frequency residual curve, shown in black. We derived the magnetic flux of the active region by integrating the line-of-sight magnetic field component across the entire region of interest. The cadence of observations was 45 seconds, which allowed us to identify oscillations in the active region with periods ranging from 90 seconds to 200 minutes. Black triangles mark the midpoints of the hourly time intervals T1-T6, which were selected for a detailed analysis of the oscillations. The horizontal dashed lines indicate the upper and lower boundaries of the reliability interval for high-frequency signal variations of about 1$\sigma$. The dotted line indicates the background field value before its increase.

We see that oscillations of varying intensity are recorded throughout the observation period. These oscillations demonstrate an increase in signal variations as the magnetic field level increases and an active group develops (Figure \ref{fig:1}). We suppose that the flux increase and its expansion beyond the background fluctuations of about one sigma in the T2 interval are the first signs of pore formation at the photosphere. The increase in magnetic flux is accompanied by a sharp increase in oscillations in the T3 interval, when a strong low-frequency wave train of 5-minute oscillations appears. The peak of magnetic flux fluctuations is recorded in the T4 interval, which corresponds to the period of sunspot formation. Subsequently, the fluctuation level decreases, marking the completion of sunspot formation and the onset of their decay during intervals T5–T6.

To obtain information about the spectral parameters of the detected oscillations, we used wavelet data analysis \citep{1998BAMS...79...61T}. This method is required because the oscillation period varies over time, making the Fourier transform unsuitable. This allow us to obtained good spectral and temporal resolution and to track the changes in separate harmonics over time.

Figure \ref{fig:2}b shows the wavelet power spectrum in the period range from 1.6 to 200 minutes. The blue color indicates the background on a logarithmic scale where the signal exceeds the 1$\sigma$ level. It is evident that the increase in magnetic flux is associated with the formation of pronounced oscillations. We divided the entire spectral range into five consecutive bands, labeled with Roman numerals (I–V). The following periods were identified: 50–200 minutes (peak $\sim 120$ minutes), 30–50 minutes (peak $\sim40$ minutes), 17–30 minutes (peak $\sim 22$ minutes), 10-17 minutes (peak $\sim 13$ minutes), and 4-10 minutes (peak $\sim 5$ minutes). The bands is bounded by horizontal dotted  lines.

We have prepared a wavelet significance test for Figure \ref{fig:2}b, following the standard procedure described in \cite{1998BAMS...79...61T}. We confirm that all selected spectral components lie above the background and are therefore not noise artifacts. A global low-frequency harmonic of approximately 120 minutes is present continuously throughout the observation period, reaching  a maximum value during the formation of pores and sunspots (T3 and T4 intervals). The black contour marks this time interval with the 95\% significance level. These quasi-periodic oscillations exist in both positive and negative polarities of the sunspots. The peaks in both flux curves demonstrate a strong correlation with each other. This may indicate that the subsurface magnetic fields themselves exhibit inherent long-period oscillatory behavior.

For higher-frequency components, time delays between the onset of oscillations during the magnetic flux rise and maximal value are noted. We see in Figures~\ref{fig:2}b, c that the components with a period of $\sim40$ and $\sim22$ minutes intensifies as a wave trains almost about day before the first signs of a new active region appear in the T2 interval. At this time, oscillation enhancements also occur in the higher-frequency components at $\sim13$ and $\sim6$ minutes, although they appear as separate peaks. This behavior may indicates its possible predictive nature. The component with a period of 13 minutes emerges after the formation of pores and continues until the end of observations. The maximum of the highest-frequency harmonic, which has a period of about 5 minutes, appeared after the formation of the first sunspots.

It should be noted that the first presence of the 5-minute harmonic was recorded in the growth phase of magnetic flux  (T3 interval). During this time, a brief, approximately 1.5 hour-long, but very strong increase in oscillations with this  periodicity was observed. On the photosphere, this event is associated with the formation of the first pores and umbrae of sunspots. The event is indicated by the ellipse in Figure \ref{fig:2}b and is shown enlarged in panel (a). It can be seen that the oscillations are superimposed on the envelope as a low-frequency curve with a maximum amplitude and a period of approximately 100 minutes.

	\begin{figure*}%[htpb]
		\centering
\includegraphics[width=15cm]{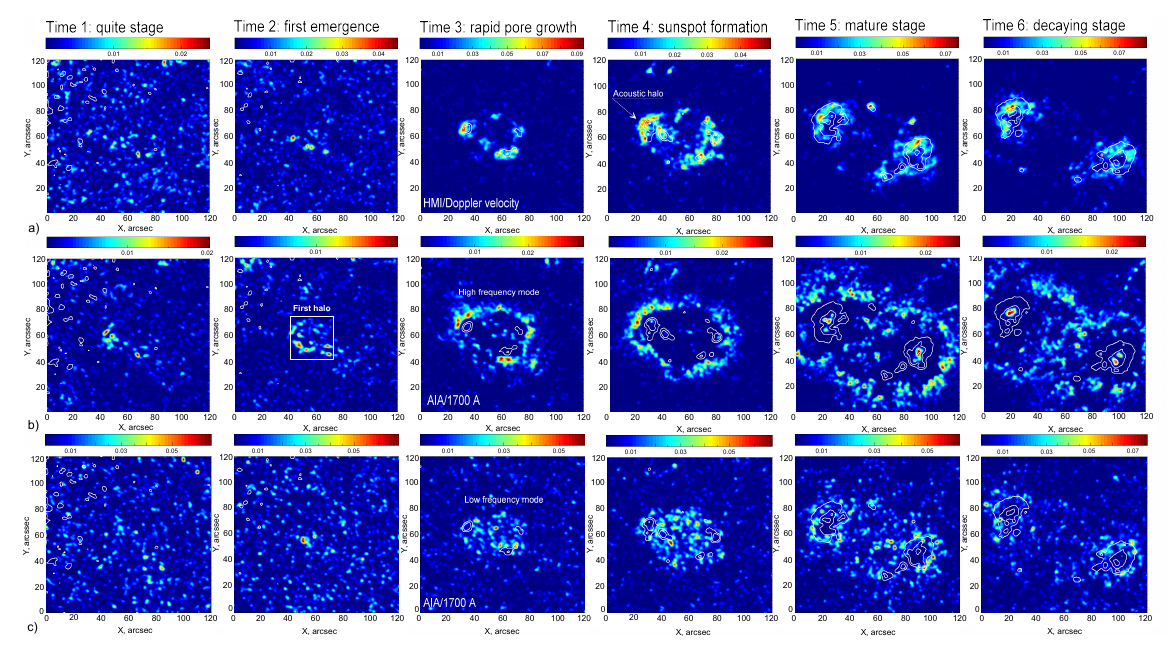}
\caption{Narrowband images of oscillation sources at different stages of active region development: (a) Doppler velocity and (b, c) 1700~{\AA} wavelength. Arrows mark the high-frequency mode source in the form of an acoustic halo. The low-frequency mode (c) appears as multiple point-like sources filling the intersunspot region and coinciding with the facular region. The brightness of the sources is proportional to the oscillation power. Contours show the umbral and penumbral boundaries. The square indicates the region where the first pores appear in the 1700~{\AA} channel.}
\label{fig:3}
\end{figure*}

Figure \ref{fig:2}c shows the time evolution of the calculated narrowband power above background for the five spectral bands, indicated in blue. The gray shaded contours represent smoothed changes in oscillation power. A clear time shift between the spectral power peaks of the detected harmonics is observed, represented by a sloping dashed line. We found that the power of the wave trains increases approximately one day before the first signs of the recorded increase in full power, while the level of this increase depend on the specific spectral band. It can be concluded that as the magnetic flux increases, low-frequency oscillations reach a maximum, followed by higher-frequency components.
 	
\subsection{Spatial and Temporal Dynamics of Narrowband Oscillation Sources}
						
The significant harmonics identified in Section 3.2 of magnetic field variations reflect the evolution in the oscillation spectrum as the active region formed. To study the spatial distribution of harmonic sources and their temporal variations, we applied the PWF analysis \citep{2008SoPh..248..395S} to construct the image cubes for different wavelengths. We studied the temporal variations of the LOS magnetic field strength, continuum intensity, Doppler velocity, and ultraviolet emission at wavelengths of 1700~{\AA}, 304~{\AA}, and 171~{\AA}, and constructed narrowband image cubes for each of them. This made it possible to trace how the spectral structure of oscillations changes with the appearance of a new magnetic flux, and to obtain information about the oscillation power and sources shape in the high-to-low frequency range. Furthermore, we were able to establish a relationship between the source origin height and their spatial and temporal variations.

Figure \ref{fig:3} shows an example of narrowband sources prepared at different time stages for Doppler velocities and UV emission at 1700~{\AA}. These sources form at the boundary between the temperature minimum and the photosphere, clearly reflecting changes in the magnetic field. They primarily highlight bright regions where anchored bundles of magnetic field lines are concentrated. 

Panels (a) and (b) of Figure \ref{fig:3} show the sources of high-frequency oscillations with $\sim 2$ minute periods for Doppler velocity and 1700~{\AA} emission, respectively. Panel (c) shows the distribution of low-frequency oscillations peaking near 16 minutes in the 1700~{\AA} channel. The arrow indicates the emerging acoustic halo around the active region. At the mature stage, the oscillation power is maximal. The square indicates the region where the first signs of pores appear in the T2 time interval. The boundaries of the umbra and penumbra, as well as separate pores in continuum, are shown by contours.

We can see in Figure \ref{fig:3} the presence of oscillation sources at both high and low frequencies. Low-frequency oscillations are located between sunspots, comprised multiple point sources, and coincide with the faculae. As this region develops, clearly visible at low frequencies (lower panels), it expands and encompasses the entire interspot region. The maximum area is reached during sunspot formation, then declines and dissipates into separate spatial components, located on the outer borders of the penumbra \citep{2013A&A...554A.146K}.

Strong high-frequency oscillations are primarily concentrated in pores, sunspot umbrae, and at the facular boundaries, forming an acoustic halo and moat (\cite{Braun1998, BraunLindsey1999}). Their temporal dynamics are related to the formation of point sources, the increase in occupied area, the merging of nearby pores, and the formation of umbrae. In developed sunspots, we also observe umbra fragmentation with the formation of dark nuclei. There is a correlation between the location of sources with a strong magnetic field (Figure \ref{fig:1}) and the sources of powerful oscillations.

The power of the detected oscillation sources  significantly increases compared to the quiet stage. The possible interpretation of this is the emergence of magnetic flux tubes and the formation of magnetic flux ropes. These flux ropes may act as magnetic waveguides along which sound waves begin to propagate from the subphotospheric level, subsequently transforming into slow magnetoacoustic waves. 

A gradual increase in the flux rope diameter leads to an increased possibility of wave penetration into the upper atmosphere and an increase in the observed oscillation power. The spatial structure of such waveguides and their height dependence have recently been studied based on multi-wavelength research \citep{2020NatAs...4..220J, 2024MNRAS.529..967S, SychYan2025}. This provides independent support for the physical picture that we invoke. 

We divided the spectral peak values into two ranges: from 0.6 to 10 minutes (high frequencies) and from 10 to 30 minutes (low frequencies), depending on the wavelength and the temporal stage of the group development. At low frequencies, the same broad peak in oscillation power is observed for all studied wavelengths. It occurs at a frequency of about 1 mHz, which corresponds to a period of about 16 minutes.

For high frequencies, these values vary depending on the wavelength. Their appearance is recorded at all studied time intervals. The following peaks of periods are identified: for the LOS magnetic field - 2.3, 4.5, and 7.5 minutes; for continuum - less than 2.0, 4.0, and 7.5 minutes; for Doppler velocity - 5.0, and drift from about 1.6 to 3.0 minutes; for the 1700~{\AA} wavelength - less than 1.0, 4.0, and drift from 2.5 to 7.5 minutes; for the 304~{\AA} and 171~{\AA} wavelengths - the oscillations are less than 1.0, 4.0, and drift from 2.5 to 7.5 minutes.

	\subsection{Spatial Separation of Sources with Magnetic Field Strength Thresholds}

\begin{figure*}%[htpb]
		\centering
\includegraphics[width=15cm]{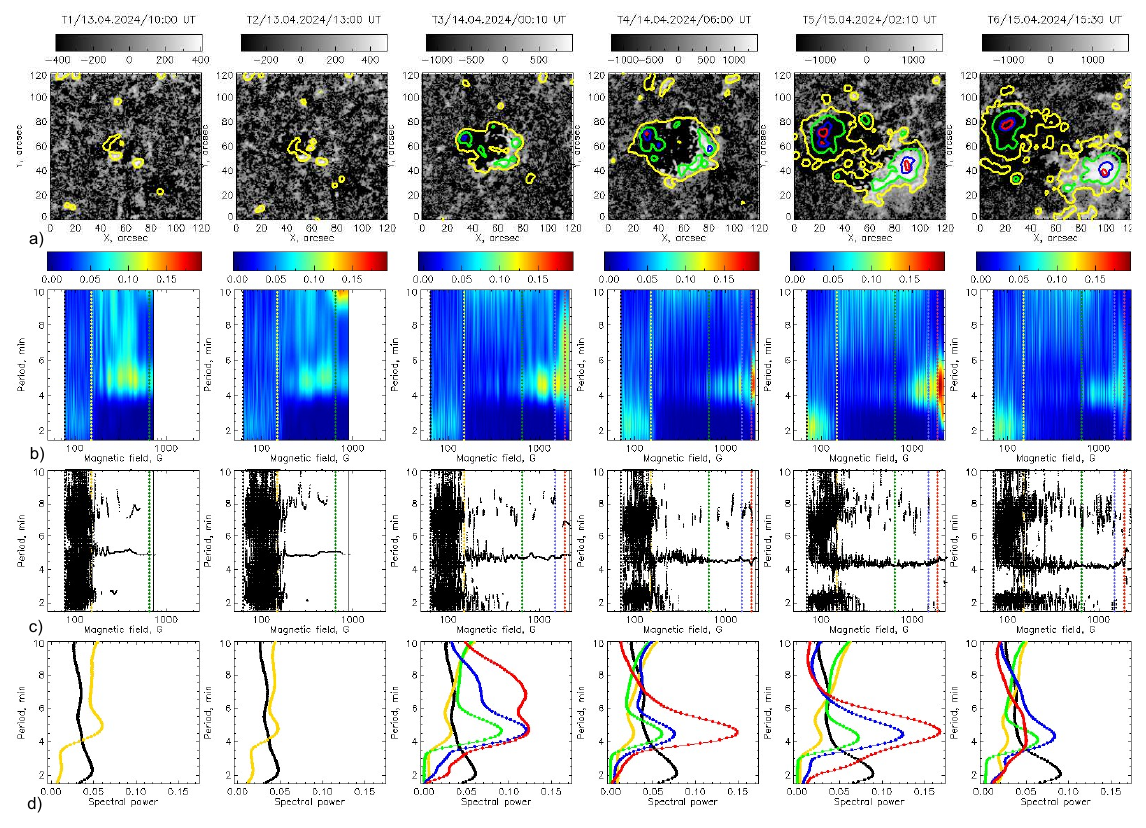}
\caption{(a) LOS magnetograms for six one-hour intervals of the development of active region NOAA 13641. (b) \textsl{B–P} diagrams of the dependence of the oscillation power on magnetic field strength and period.  (c) Skeletons of the power extrema of the diagrams. (d) Local power spectra for selected spatial structures. The color bars display the value of images and oscillation power. The color coding of the contours, vertical borders and spectra corresponds to different structural elements: black—quiet Sun, gold—faculae, green—penumbra, blue—umbra, and red—pores/dark nuclei.}

\label{fig:5}
\end{figure*}

The field development on the vector magnetograms (Figure \ref{fig:1}, lower panels)  begins with small regions, which then intensify. The occupied field area increases, with a consistent divergence and the formation of regions associated with separate sources in the group, indicated as colored contours in the diagrams (Figures~\ref{fig:5}--\ref{fig:10}, upper panels). The boundary of the magnetic field encompassing the facular region is marked in yellow, the sunspot penumbra in green, the sunspot umbra in blue, and the dark nuclei  of the umbra in red. Their values correspond to field strengths of 150, 650, 1500, and 1900 G. A value of 50 G was chosen as the lower boundary of the quiet Sun. A comparison with the visible boundaries of the sources at the photosphere level in the continuum (Figure \ref{fig:1}, upper panels) showed their complete correspondence with each other.

The choice of field strength is based on the  obtained diagrams, which clearly show distinct boundaries separating the oscillation power, both by period and by field strength. These boundaries are present not only in the magnetic field but also in all wavelengths, indicating a relationship between the boundaries of the oscillation sources and the associated magnetic field strength. All changes in the
oscillation periods occur within these sources, despite the different angular sizes during their development.

\begin{figure*}%[htpb]
		\centering
\includegraphics[width=15cm]{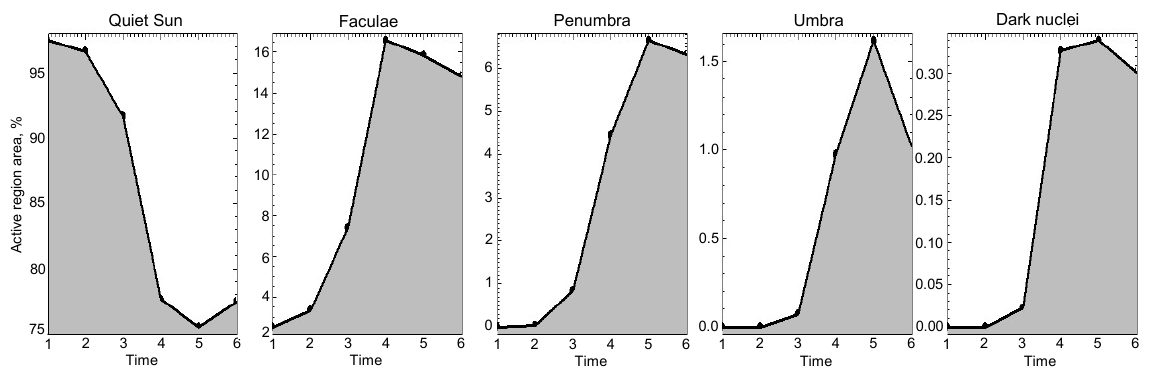}
\caption{Temporal evolution profiles of the areas (in percent of the total active region area) occupied by the selected spatial structural elements during the magnetic flux emergence for the six intervals T1–T6.}
\label{fig:4}
\end{figure*}

We calculated how the area of the identified sources changed during the emergence of a new magnetic flux at times T1-6. Figure \ref{fig:4} shows the change profiles of the regions in the active region, bounded by the field level on the vector magnetograms.

As can be seen at time T5, when the sunspots are fully formed, the component areas reach their maximum values. Their percentage of the entire group area varied and amounted to 6.6$\%$ for the penumbra, 1.6$\%$ for the umbra, and 0.3$\%$ for the dark nuclei of the umbra. The facular area grew from 2.5$\%$ at the stage of the first signs of the field's emergence to a maximum value of 16.6$\%$ at time T4, during sunspot formation. The formation of pores, sunspots, and the faculae region  led to a decrease in the quiet Sun's area, from 97.5$\%$ during the quiet stage to 75.5$\%$ during the mature stage of sunspots.

\subsection{Analysis of Oscillations with \textsl{B–P} Diagrams}

\subsubsection{Oscillations at the Temperature Minimum and Photospheric Levels}

Figure \ref{fig:5} presents the data processing of one-hour observation of the LOS magnetic field for the six temporal stages (Figure \ref{fig:1}). Panels (a) show the successive appearance of the new bipolar magnetic field in the LOS magnetograms. Panels (b) display the constructed \textsl{B–P} diagrams, panels (c) show their skeletons in the form of extrema of the oscillation periods, and panels (d) present the local spectral profiles for the identified structural regions on the Sun.

Two strong spectral components are distinguished in the magnetic field variations (panels b, c), associated with oscillations of about 3- and 5-minute periods. The oscillations with 2-3 minute periodicity are present everywhere in the quiet Sun  (black profiles in panels d) for all time intervals. As the new magnetic flux emerges, they penetrate into the facular region up to the umbral boundaries. The global 5-minute component exists throughout the whole active region. The power of these oscillations increases with the strengthening of the magnetic field and the development of the sunspot's umbra and penumbra. A lower-frequency component of about 8 minutes is also visible, but its power is insignificant.

\begin{figure*}%[htpb]
		\centering
\includegraphics[width=15cm]{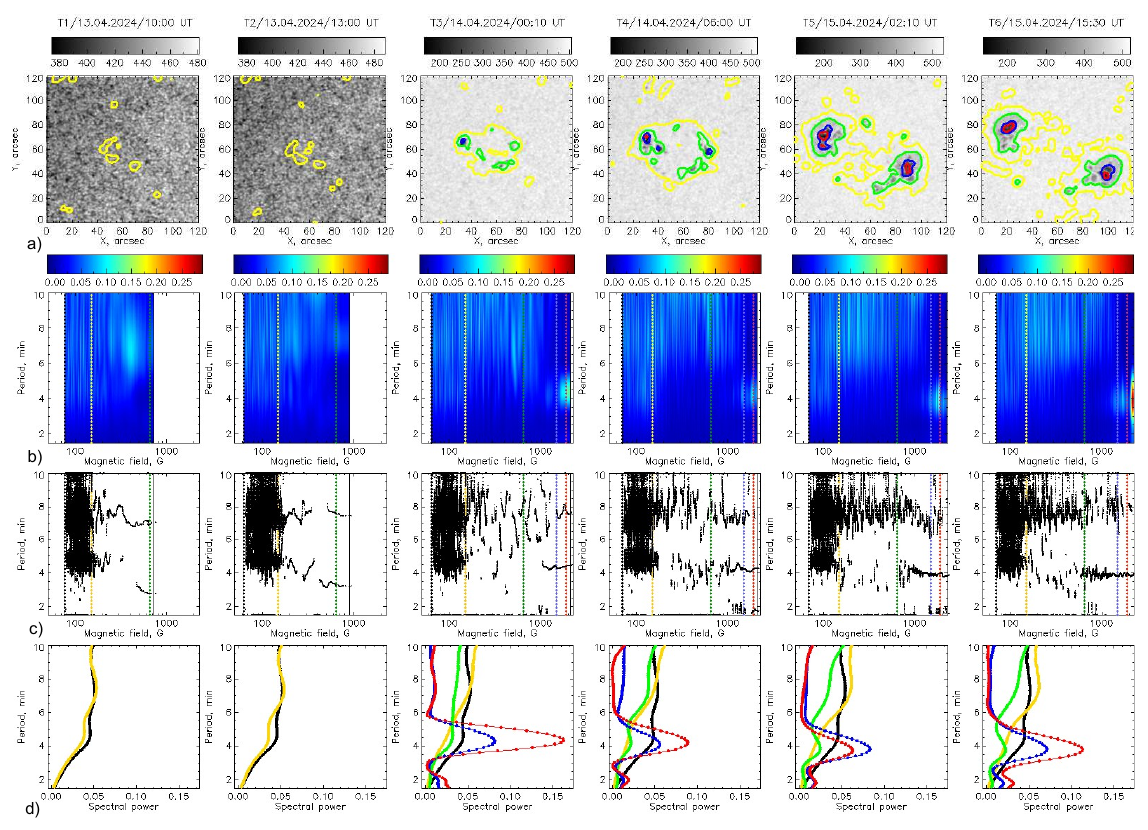}
\caption{Same as Figure \ref{fig:5}, but for oscillations of the continuum.}
\label{fig:6}
\end{figure*}

\begin{figure*}%[htpb]
		\centering
\includegraphics[width=15cm]{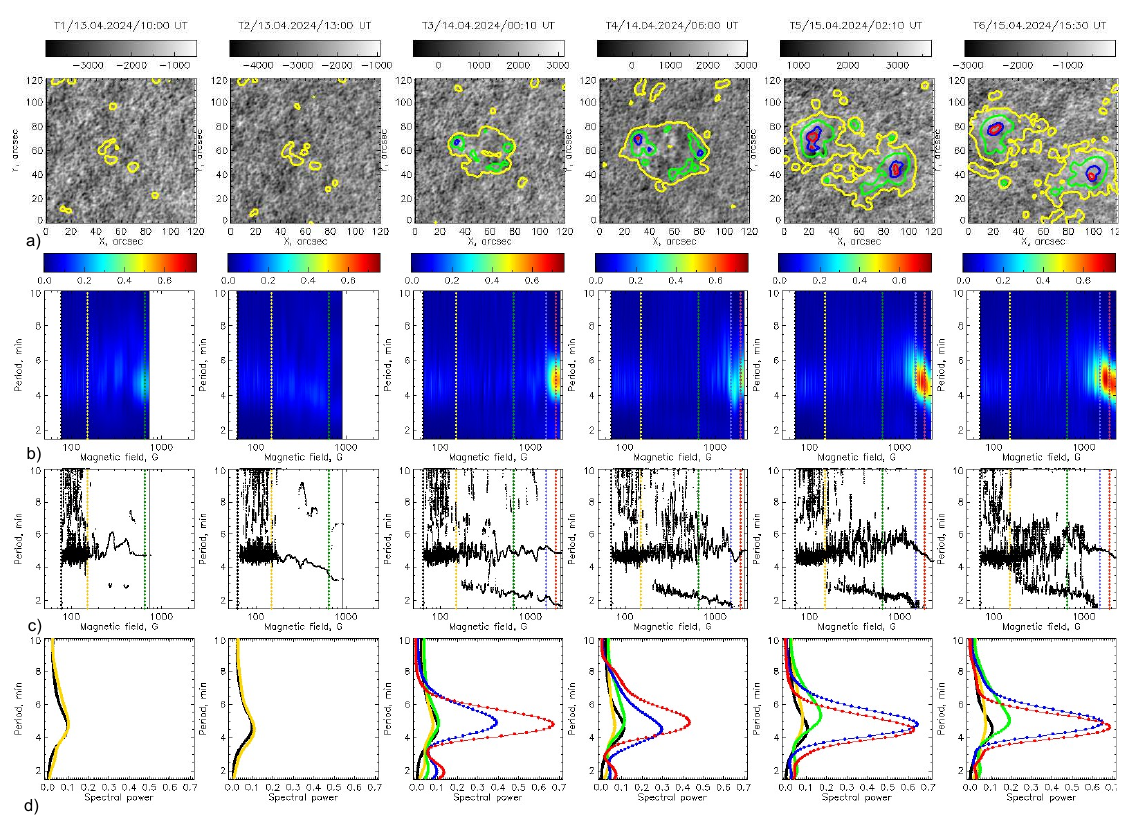}
\caption{Same as Figure \ref{fig:5}, but for Doppler velocity. }
\label{fig:7}
\end{figure*}

For the oscillations of the continuum at the photospheric level (Figure \ref{fig:6}), a strong spectral component with a period of about 4 minutes is characteristic \citep{2003ApJ...586.1409C}. Its appearance correlates well with the enhancement of 5-minute Doppler velocity oscillations at the moment of the first pore formation (interval T3, Figure \ref{fig:7}). Subsequently, this component transforms into a stable mode without noticeable frequency drift, gradually covering all structural elements of the formed sunspots — penumbra, umbra, and 
dark nuclei. In addition, a low-frequency component in the 7–8 minute period range is detected, which is localized predominantly in the facular region. Its maximum power is reached in intervals T5–T6, corresponding to the phase of maximum development of the active group.

Figure \ref{fig:7} presents the \textsl{B–P} diagrams and images of oscillation sources for the Doppler velocity, measured at a height of about 140–150 km above the photosphere. The analysis shows the presence of a global spectral component with a period of about 5 minutes, which is present throughout the group at all time intervals. The maximum power of this component is reached at interval T3, when a sharp enhancement of 5-minute oscillations in the magnetic field (Figure \ref{fig:2}) and the emergence of new pores without developed umbrae are observed (Figures \ref{fig:7}a). In mature sunspots (intervals T5–T6) with strong magnetic fields of about 2300 G, minor changes toward higher frequencies are detected, attributed to the development of the umbra.

A high-frequency spectral branch with positive period drift from 3.0 to 1.6 minutes was found. Its formation is first observed in the region of the future facular region at interval T2, simultaneously with the first signs of flux emergence in the 1700~{\AA} channel (Figure \ref{fig:3}b). Subsequently, the period drifts with the appearance of high-frequency components, and at intervals T3–T5 a separate component is formed, covering both the facular region and the sunspot penumbra. All changes occur with increasing magnetic field strength up to 2300 G. It is suggested that this component is associated with the formation of the so-called acoustic halo, varieties of which form both at the boundaries of the facular region and in the sunspot penumbra.

\begin{figure*}%[htpb]
		\centering
\includegraphics[width=15cm]{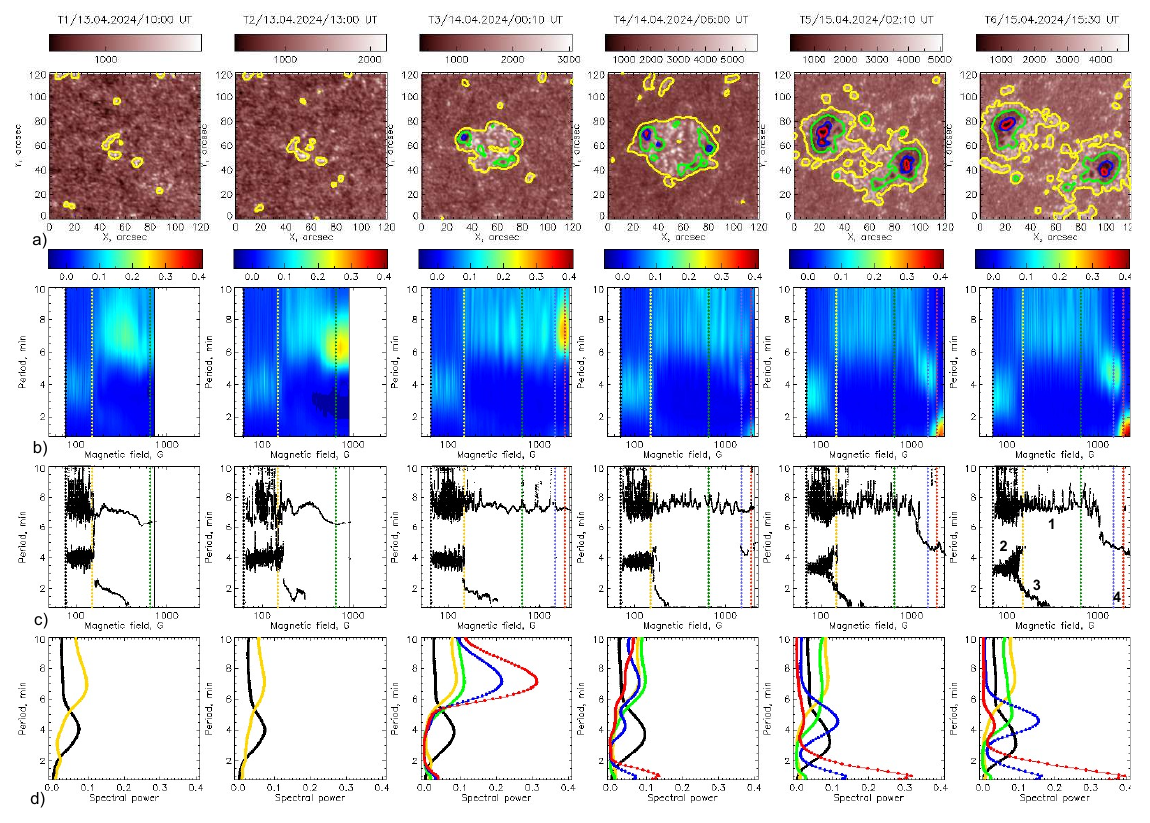}
\caption{Same as Figure \ref{fig:5}, but for oscillations of the UV intensity in the 1700~{\AA} wavelength.
The numbers indicate the spectral components.}
\label{fig:8}
\end{figure*}

For the oscillations of the UV intensity at 1700~{\AA}, which is formed at a height of about 360 km above the photosphere, four spectral components are characteristic (Figure \ref{fig:8}). These components are marked by numbers. The first low-frequency component without noticeable frequency drift in intervals T1–T4 has a period of about 7.5 minutes and is present everywhere — from the quiet Sun to the sunspot umbra with maximum amplitude in the facular region. Changes with drift toward higher frequencies begin to appear in intervals T5–T6, when the emergence of strong magnetic fields in sunspots leads to a change in the inclination angle of the field lines, from parallel to the solar surface in the facular region to inclined in the penumbra and vertical in the umbra. The change in the inclination of the field lines is directly related to changes in the cutoff frequency of the observed oscillations, described by a cosine dependence \citep{2012ApJ...746..119R, 2014A&A...561A..19Y}. Bundles of field lines form diverging structures with different inclination angles, which leads to frequency drift and the formation of high-frequency oscillations.

The second component with a period of about 3–5 minutes is characteristic for the quiet Sun and coincides with the global 3-minute component previously reported by \cite{Berretti2024} for the magnetic field (Figure \ref{fig:5}). Its power remains almost unchanged over time, with a slight frequency drift from 4 minutes in the quiet state (interval T1) to 3 minutes (interval T6). This likely reflects the global nature of the 3 minute oscillations, previously described in \cite{ Chae2015, 2023LRSP...20....1J}. We also detected a high-frequency periodicity of less than 2 minutes in dark nuclei, which are connected to the highest magnetic field regions.

At the boundary of the facular region and the quiet Sun, a third component is detected with a strong drift toward higher frequencies, confined to a narrow range of magnetic field variation of about 100–300 G. This spectral branch, as in the Doppler velocity oscillations (Figure \ref{fig:7}) is assumed to be associated with the formation of an acoustic halo at the height of EUV emission generation. The difference is that in the  1700~{\AA} channel the halo covers the boundaries of the facular region with weak magnetic field (Figure \ref{fig:3}b). For the Doppler velocity, the halo extends not only to the facular region but also to the sunspot penumbra.

The fourth component with a period of about one minute arises in the region of strong magnetic fields ~2200 G and is associated with the formation of dark nuclei. It first appears at interval T4, when the maximum values of the global magnetic flux are observed (Figure \ref{fig:2}). The power of oscillations in them increases and reaches its highest value at interval T6 in fully developed sunspots. Similar high-frequency oscillations were previously detected in developed sunspots as periodic spikes occurring in point-like sources located along the inner border of the umbra in the 1700~{\AA} channel. Their footpoints are related to the sources of localised umbral flashes of the second type found in \cite{2018A&A...618A.123S}.

A comparison of the detected high-frequency acoustic halos for the Doppler velocity and the 1700~{\AA} emission shows a difference in angular size. In the lower layers at a height of about 150 km, the halo for the Doppler velocity forms near pores and sunspots, outlining them (Figure \ref{fig:3}a). Here, high magnetic field values are common, which is clearly seen in the behavior of the drifting component on the skeleton (Figure \ref{fig:7}c) with partial coverage of the facular region and penumbra. The diameter of the halo at this height is minimal. At a greater height, about 360 km, corresponding to the generation of EUV emission, the angular size of the halo in the group increases (Figure \ref{fig:3}b), with a shift toward the boundary of the facular region with low magnetic field. This behavior indicates an expansion of the field line bundle with height between the two spectral lines and an increase in the refraction region which is responsible for the halo formation.

A comparison of the halos at the two wavelengths for different times shows that at the initial stage of flux emergence, the difference in their spatial localization is minimal. Subsequently, with the formation of pores and sunspots, this difference increases and reaches a maximum for the fully formed group. This behavior is characteristic of expanding bundles of field lines emerging from sub-photospheric layers.

It should be noted that the first signs of the halo (Figure \ref{fig:3}b) appeared in the AIA 1700~{\AA} images at time T2. In the same period, the continuous transition of the global magnetic field curve beyond the background level was recorded (Figure \ref{fig:2}). This indicates the first signs of the appearance of new field, which allows us to consider the emergence of acoustic halos as a predictive factor for the formation of a new active region.

\begin{figure*}%[htpb]
		\centering
\includegraphics[width=15cm]{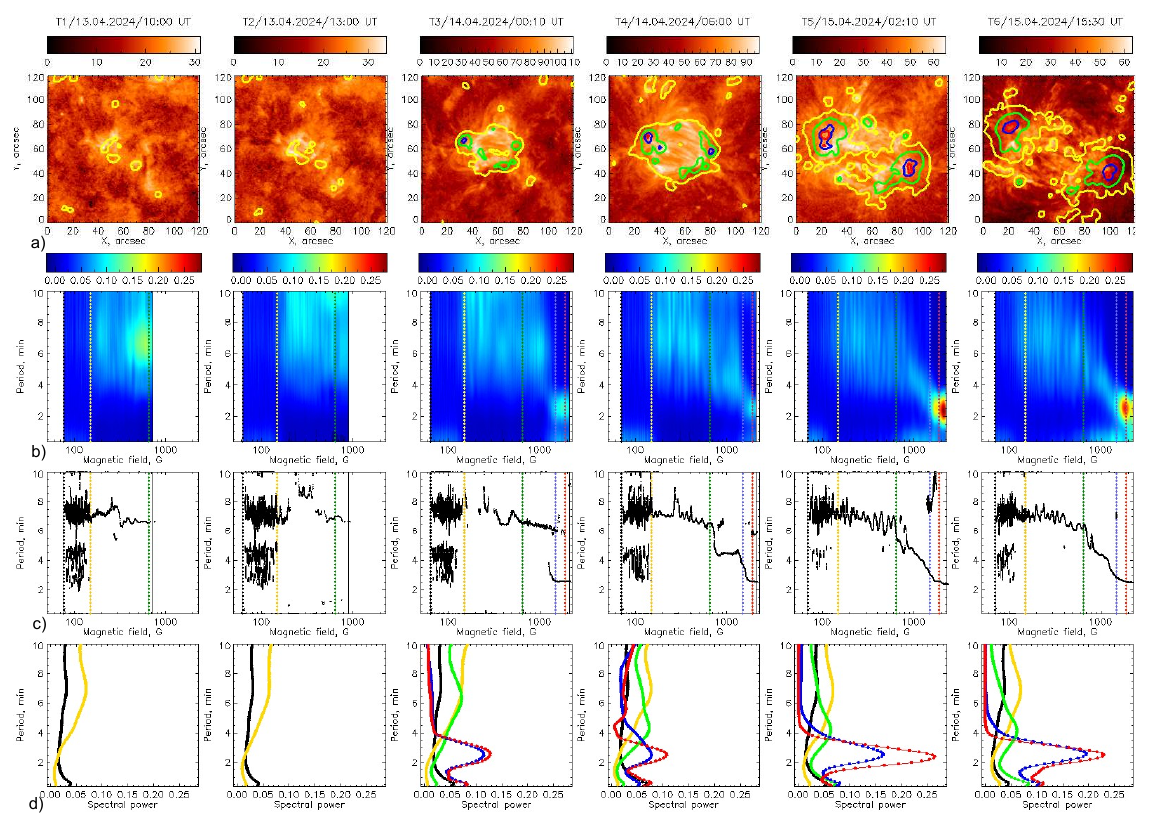}
\caption{Same as Figure \ref{fig:5}, but for oscillations of the intensity in the 304~{\AA} wavelength.}
\label{fig:9}
\end{figure*}

\subsubsection{Oscillations at the Chromospheric and Coronal Levels}

All the seismic changes described above occurred against the background of the emergence of new magnetic flux at the photospheric level. To analyze the evolution of oscillatory processes in higher layers, we used SDO/AIA observations in the 304~{\AA} line, corresponding to chromospheric heights, and the coronal 171~{\AA} line channel. Figures~\ref{fig:9}--\ref{fig:10} show the derived \textsl{B–P} diagrams with images of sources.

At the early stages of the group development at 304~{\AA} (Figure~\ref{fig:9}), we detect low-frequency oscillations with a period of about 7 minutes. They occupy the quiet Sun region with magnetic fields up to 150 G, with subsequent amplification in the zone of the future facular {region (fields 150–650 G). At interval T3, a 3-minute component appears, localized in the region of the first pores and forming umbrae. Its appearance is associated with strong fields of about 2000 G in the developing umbra and is accompanied by an enhancement of 5-minute oscillations at the photospheric level. At intervals T3–T6, a significant growth of high-frequency oscillations is observed during the formation of dark nuclei. In parallel, the diagrams show a periodicity of less than one minute, present both in the sunspot regions and in the quiet Sun.

It should be noted that a simultaneous enhancement of oscillations at low frequencies occurs in sources located in the region of the forming penumbra. These regions are directly related to the appearance of the facular region at the photospheric level. At chromospheric heights, this implies a change in the magnetic field structure and a transition from the horizontal field orientation in faculae (Figure \ref{fig:9}a) to inclined fields in sunspots. 

The spectral structure of the sources in the facular region shows the presence of elongated structures in the band, covering periods from 4 to 10 minutes. Their separate arrangement in the form of elongated structures indicates the existence of regions with a specific magnetic field where broadband oscillations are observed. We suppose that they are presumably generated by vertical oscillations of low loops.

\begin{figure*}%[htpb]
		\centering
\includegraphics[width=15cm]{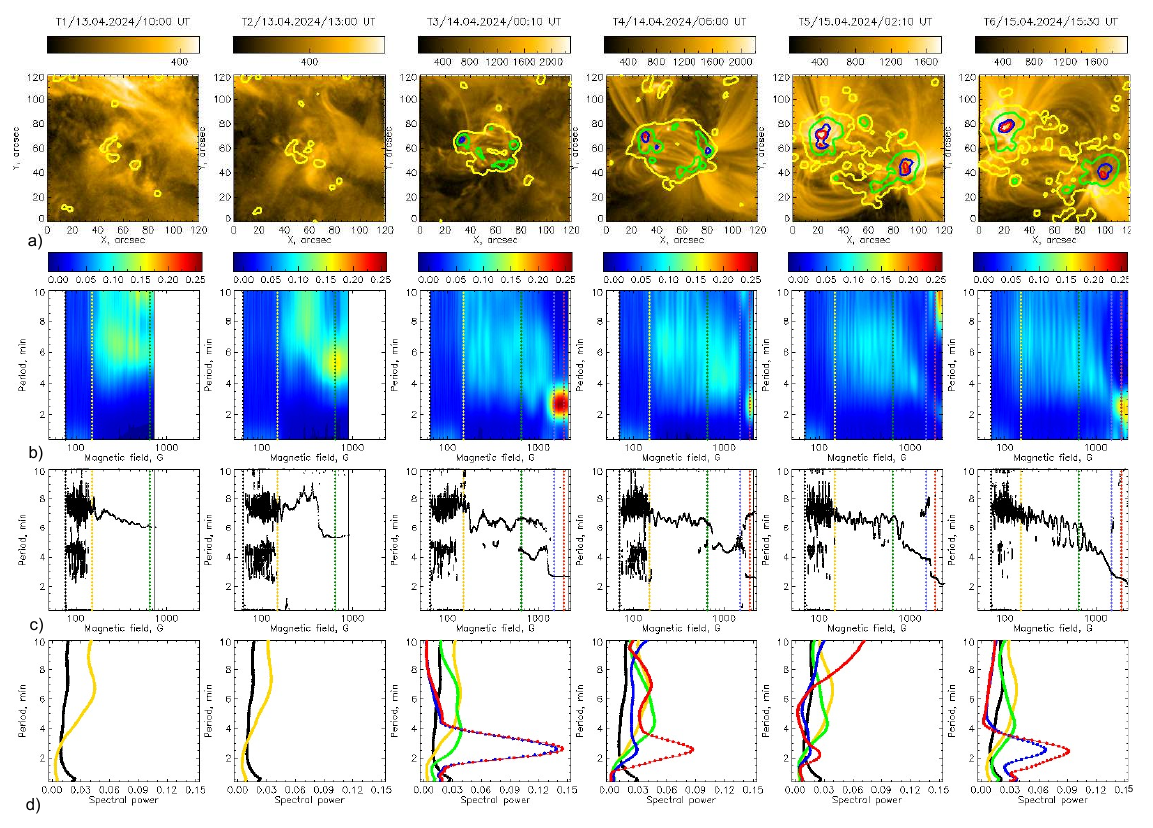}
\caption{Same as Figure \ref{fig:5}, but for oscillations of the intensity in the 171~{\AA} wavelength. }
\label{fig:10}
\end{figure*}

As the magnetic field strengthens in intervals T4–T6, sunspots form. It is suggested that the expansion of the emerging flux tubes can lead to the observed period drift. The main reason for this behavior is the increase in the inclination of the magnetic field lines along which slow magnetoacoustic waves propagate. This leads to a change in the wave cutoff frequency, with the formation of a high-frequency component in sunspots and a low-frequency one in the penumbra and facular regions \citep{Roberts2006, 2015LRSP...12....6K}.

At the coronal level (Figure \ref{fig:10}), the development of active region NOAA 13641 in the T3 interval begins with the formation of  loops anchored in new pores as the footpoints of a bipolar group. Subsequently, an arcade of low loops forms, connecting the sunspots formed in the T4-T6 interval. As magnetic flux emerges, the height of the closed loops between them increases. Some of the loops begin to extend beyond the group and connect to nearby active regions.  This leads to the formation of open loops with large inclination angles  to the solar surface.

Analysis of the \textsl{B–P} diagrams for the 171~{\AA} channel shows that the periods of the spectral components and their temporal evolution approximately match those observed at the chromospheric level in the 304~{\AA} line. As the flux emerges, a transition occurs from weakly inclined fields in the facular regions with long oscillation periods to short periods in the vertical fields of new sunspots. In diagram (Figure \ref{fig:10}b,c), this transition manifests as a drift of the low-frequency component from seven to two minutes, possibly caused by the change in the cutoff frequency in inclined field lines along which waves propagate.

The main difference between the 304~{\AA} and 171~{\AA} channels is that the highest power of the high-frequency 3-minute oscillations at coronal heights is localized predominantly in the region of dark nuclei, while the angular size of the sources decreases with height. Such differences can be explained by the fact that oscillations reach coronal heights through propagation in vertical waveguides \citep{2020NatAs...4..220J} rooted at these points of the umbral center. In the lower layers, at the chromospheric level, their transverse size is larger, covering a significant portion of the umbra. In the corona, this size decreases  because the bundle of magnetic waveguides narrows with increasing height due to the stratification and the separation of peripheral field lines from the central ones. 

\begin{figure*}%[htpb]
		\centering
\includegraphics[width=15cm]{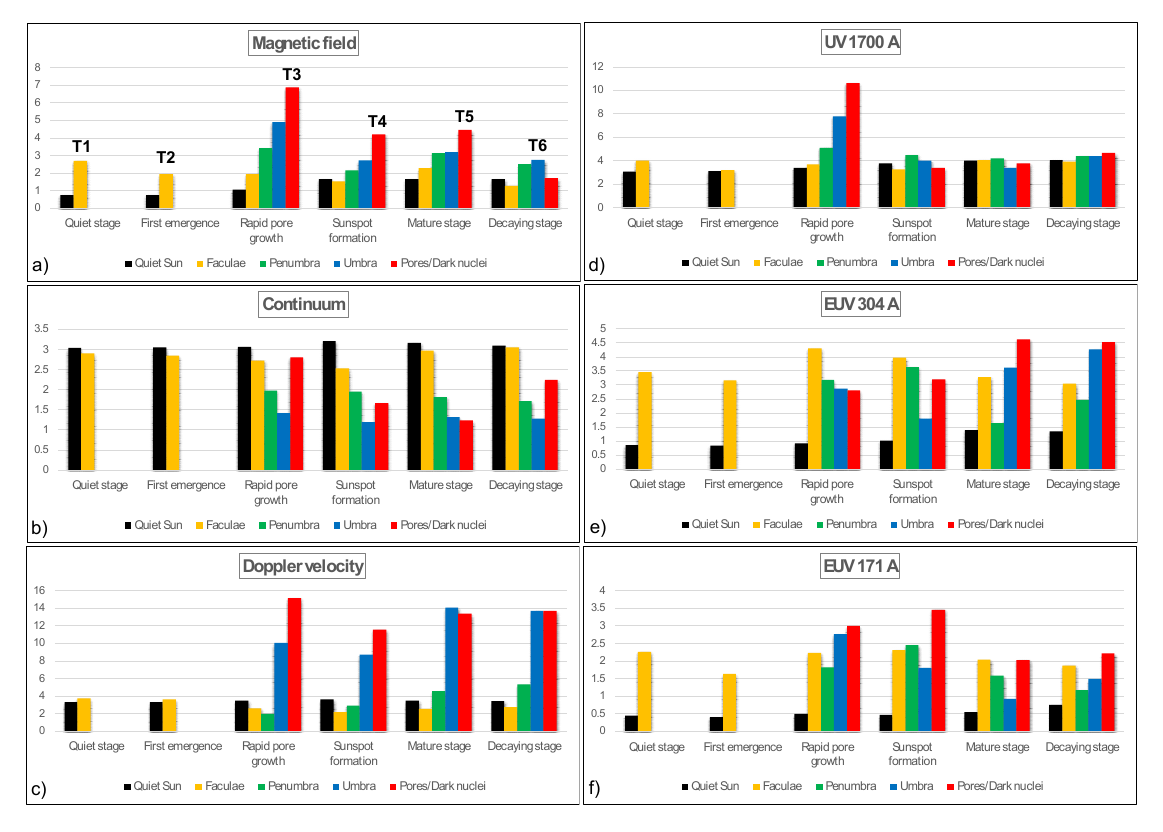}
\caption{Diagrams of the global spectral power of oscillations for separated sources at different wavelengths: LOS magnetic field (a), continuum (b), Doppler velocity (c), 1700~{\AA} (d), 304~{\AA} (e), and 171~{\AA} (f), as a function of temporal development stages T1-6. The color coding corresponds to the following sources: quiet Sun (black), faculae (gold), penumbra (green), umbra (blue) and pores/dark nuclei (red).}
\label{fig:11}
\end{figure*}

\subsection{Temporal Dynamics of Oscillations in Active Region}

In the \textsl{B–P} diagrams, sources of oscillation in active region NOAA 13641 were identified, corresponding to quiet Sun, faculae, penumbrae, umbrae and dark nuclei. Each source occupies a specific range of magnetic field strength. We integrated the oscillation power over a range up to 10 minute periods, followed by normalizing to the number of points in the source. This allowed us to construct profiles of local spectra for each wavelength and time interval (Figures ~\ref{fig:5}--\ref{fig:10}, bottom panels). The average global powers for each time interval was calculated as the sum of the local power for each source over the period range. This made it possible to trace their changes over time. Figure \ref{fig:11}  shows the resulting power diagrams. Oscillating sources are indicated by color: quiet Sun (black), faculae (gold), penumbra (green), umbra (blue), and pores or dark nuclei (red).

An analysis of the oscillations of the LOS magnetic field (Figure \ref{fig:11}, a) showed a temporal sequence of activation of oscillating sources. During the quiet period (T1), weak oscillations are observed in the quiet Sun and facular region. When the first signs of pores appear (T3), the oscillations intensify in all emerging structural elements of AR. The maximum value of the oscillation indicates that pores are powerful sources of magnetic oscillation when the field emerges. After the formation of stable sunspots, their power drops rapidly. A similar evolution occurs with other sources, such as umbrae, penumbrae, and dark nuclei. The facular region has low activity throughout the observation interval. In the quiet Sun, there is a weak increase in power indicating an overall enhancement of background magnetic activity in AR atmosphere.

Fluctuations in brightness in the continuum (Figure \ref{fig:11}, b) revealed a difference compared to the behavior of magnetic field fluctuations. At stage T3, the continuum oscillation power in pores increases significantly, but remains below that in the quiet Sun and faculae. In comparison, the magnetic oscillation power in pores also increases markedly at T3 and substantially exceeds that in the quiet Sun and faculae (see Figure \ref{fig:11}, a). These relative power distributions suggest that the seismic activity at this stage may be more closely associated with magnetic processes than with the photospheric processes traced by continuum intensity. At the same time, fluctuations in quiet regions have the highest power level, indicating the dominance of periodic convective motions in the photosphere.

The Doppler velocity (Figure \ref{fig:11}, c) is characterized by very high oscillation levels. The main power is concentrated in the umbral region and dark nuclei. This power remains almost constant throughout all stages of AR development. In the umbra, the oscillation power is delayed compared to the T3 stage and becomes dominant during the mature stage of sunspot formation, even exceeding the dark nuclei. The level of fluctuations in the penumbra begins to increase as the size of sunspots (T4-6) increases and an acoustic halo forms at its boundary.

At the temperature minimum (1700~{\AA}, Figure \ref{fig:11}, d) we observe processes that combine photospheric and chromospheric characteristics. The processes are similar to the distribution of oscillation power at other wavelengths, except for the continuum. Oscillation levels remain quite high, with a rapid increase in maximum power for all sources followed by a rapid decrease to form a stable magnetic configuration associated with sunspots (T3-6). It can be assumed that these dynamics characterize the formation of stable magnetic waveguides with their gradual dissipation during the decay phase.

For the chromospheric level (304~{\AA}, Figure \ref{fig:11}, e), a strong level of low-frequency oscillations is observed in the facular 
region with a gradual decrease during the group decay. This indicates its role as the dominant source of chromospheric oscillations in active regions. The power contribution associated with the umbra and dark nuclei steadily increases, peaking in the T5–T6 interval. In contrast to the photosphere, where all structures peak at T3, the umbral structures exhibit a delayed maximum. Changes in oscillations in the penumbra (T3-6) may be associated with spatial reconfiguration of inclined waveguides during group evolution. A weak increase in background chromospheric activity is observed in quiet regions.

In the corona (171~{\AA}, Figure \ref{fig:11},f), the oscillation levels in the sources change. We again see the prevalence of powerful oscillations in the umbra and dark nuclei, but its relative contribution differs from that in the lower atmospheric layers. The appearance is delayed compared to the photospheric level, where the peak occurs at T3.  These processes appear to be related to the expansion of vertical waveguides anchored in dark nuclei, changes in the spectral composition of oscillations.  Background oscillations of the quiet Sun do not change.

\section{Discussion}

The magnetic flux variations in Figure \ref{fig:2} showed that the field emergence process is accompanied by oscillations that are registered long before the first signs of an active region appear in the optical range. The signal amplification and the variations going beyond the background at time T2 can be interpreted as a sign of the region's origin. This result is consistent with previously proposed models, according to which the emergence of magnetic flux tubes from the convective zone can generate acoustic waves before the formation of pores and sunspots \citep{Stein1991, SteinNordlund2012,Ilonidis2011}.

We can see in Figure \ref{fig:2}b that there is a consistent activation of spectral components throughout the observation period. A global low-frequency component of approximately 120 minutes exists continuously, with a power maximum during the formation of pores and sunspots (T3, T4 intervals). High-frequency harmonics in the I-IV spectral band appear almost a day before the first signs of activity near the T2 interval, but their behavior depends on their location in the spectral band. We can see that wave trains arising in band IV occur first, followed by activation of oscillations in bands III. Bands I and II are characterized by short separate flashes of wave activity over time without steady fluctuations. The behaviour of the studied components allows us to assume the existence of seismic signals of the emergence of a new magnetic field, which we observe.

Continuous high-frequency oscillations with 13 and 5 minutes periodicity occur after the field exceeds the background values with a time shift during the sunspot formation stage.  We detected a time delay between the spectral power peaks, shown in Figure \ref{fig:2}c as an inclined dashed line. This indicates that as the magnetic flux increases, a transformation of the magnetic field oscillation period occurs from large-scale background with low-frequency modes at the beginning to high-frequency oscillations in local sources at the end.

By comparing the temporal evolution of the sources and magnetic flux  in Figures \ref{fig:1}, we can divide the formation of the active region NOAA 13641 into several stages. The first stage is associated with the hidden phase of development, when the magnetic flux begins to emerge, but there is still nothing in the continuum. At this point, a low-frequency component appears in the data as a seismic precursor, which disturbs the atmosphere on long timescales. We recorded this component approximately a day before the first spatial structures became visible. During the second stage, the facular field develops, manifesting as bright points at the boundary of the emerging field and its filling. The acoustic halo begins to form here. Its appearance is associated with the global magnetic flux exceeding a background threshold (Figure \ref{fig:2}a). As the magnetic field concentrates in the facular region, the first pores appear (stage three). At this moment, shorter-period components appear on the \textsl{B-P} diagrams, and oscillations start to shift from low to high frequencies. As the pores grow, sunspots with separate umbra and penumbra form (stage four). We see a steady increase in oscillation frequency as we move from the faculae to the penumbra, and then to the umbra. An acoustic halo  appears  at the penumbra boundary. Dark nuclei with the highest-frequency harmonics begin to appear within the formed umbra.

We suggest that these results are connected with a change in the tilt of the magnetic waveguides as the magnetic field emerges, and consequently, the cutoff frequency of slow magnetosonic waves. According to wave propagation theory, the cutoff frequency for slow modes has a cosine dependence on the tilt angle of the field relative to the solar normal \citep{2006ApJ...648L.151J, 2014A&A...561A..19Y, Felipe2018}. In faculae, the field is strongly tilted with a low cutoff frequency, leading to a dominance of low-frequency oscillations in the spectrum. In the penumbra, the tilt decreases with an upward shift in the cutoff frequency and, accordingly, a shift of harmonics values to higher frequencies. 

Analysis of the oscillation sources (Figures~\ref{fig:5}--\ref{fig:10}) showed a strong correlation between the oscillation spectra and the spatial elements in the active region. On the \textsl{B–P} diagrams, we can see that each source is characterized by  specific oscillation periods and magnetic field strengths. These values are consistent across all temporal stages of the region development and wavelengths.

A global 3-minute component was detected in the LOS magnetic field oscillations throughout the quiet Sun. It begins to penetrate the facular region with field evolution without extending into the sunspot region. This result can be interpreted within the model of 3-minute oscillations where they can be generated in the photosphere and propagate along inclined field lines, but are reflected from regions with a high cutoff frequency in the vertical sunspot fields \citep{2006RSPTA.364..313B}.

A spectral  component with 4-5 minute periods was registered   in the continuum and Doppler velocity, correlating with the appearance of pores (T3 interval). Its transformation into a stable mode in the late stages indicates that the formation of a stable magnetic configuration of sunspots stabilizes the waveguide properties. This conclusion is consistent with observations showing that in mature sunspots, 5-minute oscillations are suppressed in the umbra, but are enhanced in the penumbra and facular regions \citep{2014A&A...561A..19Y,2020RAA....20....6W,SychYan2025}.

The detection of a high-frequency acoustic halo at the early stage of the T2 region's development allowed it to be considered as a prognostic factor for the formation of a new active region and the rise of magnetic flux. The first signs of a halo in the 1700~{\AA}  channel appear at time T2, simultaneously with the transition of the global magnetic flux variation beyond the background level. As shown in Figures \ref{fig:3}, \ref{fig:7} and \ref{fig:8}, the halo is recorded both in the Doppler velocity and in the 1700~{
\AA} channel. Its spatial location depends on the height of the atmospheric layer. In the lower layers, the halo borders pores and sunspots, encompassing regions with a strong magnetic field. At high altitudes, its angular size increases and shifts toward the boundary of the low-field facular region.

The observed relation between the appearance of period drift in \textsl{B-P} diagrams and the appearance of halos in narrowband images is explained by the supposition about changes in the geometry of the magnetic field. Period drift in sunspots reflects changes in the cutoff frequency of slow magnetoacoustic waves with field inclination. Halos form through refraction and reflection of high-frequency fast mode waves due to the rapid increase of the Alfven speed. They are observed predominantly in weak, highly inclined fields at the periphery of active regions \citep{2009A&A...506L...5K, 2016ApJ...817...45R}. Both effects strengthen as active regions develop and field inclinations increase, but they are not the same process.

The difference in the spatial localization of the halos, as well as their evolution from a minimal difference at the initial stage to a maximal one at the mature stage, can be explained by the emergence of expanding bundles of field lines from the subphotospheric layers. Diverging with height, they increase the refractive region responsible for halo formation. This result complements previous studies in which the acoustic halo was studied primarily for formed sunspots (\cite{Rajaguru2013}).

An analysis of the changes in oscillation power in six spectral channels (Figures~\ref{fig:11}) revealed a vertical structuring of the sources, with their sequential activation over time. At the photospheric level (magnetic field, continuum, Doppler velocity) and at the height of the temperature minimum (1700~{\AA}), the main power is concentrated in pores and dark nuclei, reaching its maximum at stage T3. There is a hierarchy of powers for each oscillation source in the form of: dark nuclei \textgreater{} umbra \textgreater{} penumbra \textgreater{} faculae \textgreater{} quiet Sun. The most significant changes are observed in the Doppler velocity. The fluctuations in the continuum primarily reflect thermodynamic processes rather than magnetic dynamics, with maximum values in a quiet Sun.

In the chromosphere, at a wavelength of 304~{\AA}, oscillation power are mainly concentrated in faculae, while sources in sunspots show lower values. The maximum values are reached during the mature stages (T5-T6), which is possibly connected with the formation of new magnetic waveguides. 

In the corona, at 171~{\AA}, the source hierarchy shifts again towards umbra structures. This may be due to changes in the cutoff frequency associated with origin of vertical magnetic waveguides anchored in the dark nuclei of the umbra. This leads to the generation of high-frequency oscillations that penetrate into the corona.

It should be noted that the intensity fluctuation power in our study is not equivalent to the wave energy flow. We suppose that for a correct energy analysis, it is necessary to make additional assumptions about the wave mode structure, plasma properties, and magnetic field geometry, which is beyond the scope of this study.

The time analysis of oscillations revealed a sequential response of various sources to the magnetic field emergence. We can see that the quiet Sun shows insignificant changes in oscillation power during flux emergence. Oscillations in faculae are activated first and provide a long-term contribution. Then, with a time delay, oscillations arise in pores, sunspot umbrae and penumbrae.  The observed activation of spectral components can be explained within the framework of the rising magnetic tube model as a function of height \cite{Fan2001,Magara2004,Cheung2008}. We suppose that in the early stages, long-period oscillations are observed in a weakly inclined field of the emerging region. As the active region develops and sunspots form, field lines become more vertical. These changes in the cutoff frequency of waves make short-period oscillations possible in later stages of the region's development.

\section{Conclusions}

We carried out a comprehensive multiwavelength study of the seismic response of the solar atmosphere to the process of magnetic flux emergence and the formation of active region NOAA 13641. The results obtained allow us to formulate the following conclusions:

    The temporal evolution of the magnetic flux is characterized by the sequential activation of the spectral components of the oscillations. 
There is a global steady harmonic of about 120 minutes, which reaches peak oscillation power during the maximum development of an active region. Higher-frequency oscillations with periods of about 22 and 40 minutes occur as wave trains on the day before the first excess of magnetic flux over the background value. Components of 5 and 13 minutes arise at the stage of sunspot formation. These sequential enhancement of the spectral components with the observed time delay between them is consistent with the evolving cutoff frequency of slow magnetoacoustic waves as the field lines become more vertical.	This process reflects the emergence of a new field and the formation of sources with different height, spatial structures of magnetic waveguides, and angle inclination.

The \textsl{B-P}} diagrams were developed using pixel-by-pixel wavelet  filtering, allowing the spectral composition of oscillations to be related to the photospheric magnetic field strength for each structural element of the active region. It was shown that each source of oscillations — the quiet Sun, facular region, penumbra, umbra, pores, and dark nuclei is characterized by a specific set of periods and magnetic field strength. 

An acoustic halo was detected, forming at the boundaries of the faculae and penumbra, both in the Doppler velocity and in the 1700~{\AA} channel. The spatial localization of the halo depends on the atmospheric level. At lower heights, it borders pores and sunspots, while at higher heights, its angular size increases and shifts toward the boundary of the facular region. The first signs of a halo in the 1700~{\AA} channel appear simultaneously with the transition of the magnetic flux variation beyond the background level. This allows us to consider the emergence of an acoustic halo as a predictor of the formation of a new active region.

A drift in the oscillation periods toward higher frequencies was detected during the transition from the facular region through the penumbra to the umbra region. We interpret this as a change in the cutoff frequency of slow magnetoacoustic waves propagating along field lines with different inclinations to the solar normal.

The study showed that the emergence of magnetic flux initiates a number of wave processes encompassing all layers of the solar atmosphere. Many magnetic waveguides of varying spatial, height, and angular scales emerge. A distinct spectral composition of wave sources with height-dependent oscillations is formed.

We suppose a clear relationship between changes in photospheric magnetic field, spatial evolution of active regions, and their oscillation spectra.  This opens new possibilities for early detection of solar activity in the future.

%%%%%%%%%%%%%%%%%%%%%%%%%%%%%%%%%%%%%%%%%%%%%%%%%%%%%%%%%%%%%%%%%%%%%%%%%%%
\normalem
\begin{acknowledgements}
The work of Robert Sych was financially supported by the Ministry of Science and Higher Education of the Russian Federation and the Chinese Academy of Sciences President’s International Fellowship Initiative, PIFI Group grant No. 2025PG0008. Zhe Xu was supported by the National Key R{\&}D Program of China (No. 2024YFA1612001). The authors are grateful to the SDO teams for operating the instruments and performing basic data reduction, and especially for their open data policy.  
\end{acknowledgements}

\bibliographystyle{raa}
\bibliography{RAA_text_Ver3}

\end{document}